%% file: paper.tex
\documentclass[11pt,a4paper]{article}

\usepackage[margin=25mm]{geometry}
\usepackage{amsmath,amssymb,bm,booktabs,graphicx}
\usepackage[colorlinks=true,allcolors=blue]{hyperref}
\usepackage{authblk}
\newcommand{\dd}{\mathrm d}
\newcommand{\reg}{\mathrm{reg}}

\title{Conditional ensembles and fluctuation geometry of regular Hayward--AdS black holes}
\author{Yuanzhang Cui\thanks{{\em email}: \href{mailto:cuiyz@hbnu.edu.cn}{cuiyz@hbnu.edu.cn}}}
\affil{Hubei Normal University, Huangshi, Hubei, 435002, China}
\date{September 8, 2022}

\begin{document}
\maketitle
\begin{abstract}
Regularity ties the mass and magnetic charge of a Hayward black hole to a single curve, correlating the fluctuations allowed by a thermal bath. We study how this restriction changes local stability in anti-de Sitter spacetime at fixed pressure and matter coupling. Starting from the Euclidean cavity action, we compare the second variation on the regular curve with the full grand canonical Hessian at the same temperature and magnetic potential. An exact decomposition shows how the constraint can remove an unstable fluctuation direction, and we determine the resulting additional stability intervals. We also calculate the correction from a Gaussian selection with finite width and obtain the Fisher information and its scalar curvature. For the reference measures considered here, this statistical geometry remains regular at finite bath parameters where the local stiffness vanishes. Thus regularity can make a black-hole state locally stable by requiring mass and charge to fluctuate together.
\end{abstract}

\section{Introduction}
Regular black-hole models replace the central curvature singularity by a smooth core while retaining an event horizon. Such geometries have been constructed in models of gravitational collapse and in Einstein gravity coupled to nonlinear electrodynamics (NED), where a nonlinear electromagnetic field supplies the matter source \cite{Hayward:2005gi,Bronnikov:2000vy}. Their thermodynamics depends on the matter source as well as the horizon geometry. In particular, parameters that control the regular core can also enter the mass, so the first law must account for their role in the matter action \cite{Ma:2014qma}.

Magnetically charged Hayward black holes in anti-de Sitter (AdS) spacetime provide a concrete example. Their first law and phase structure have been studied in an Einstein--NED model \cite{Fan:2016rih}. The regular solution belongs to a larger family with an independent Schwarzschild mass term. Eliminating this term gives the regularity condition $M=q^3/\alpha$, where $q$ is a length parameter associated with magnetic charge and $\alpha$ is the matter coupling. General constructions of regular solutions and analyses of their physical parameters clarify the roles of the total mass, the additional Schwarzschild mass and the magnetic charge \cite{Fan:2016hvf,Toshmatov:2018cks}. This parent family provides the independent variables needed to formulate the first law before restricting to regular states.

The reduction of the thermodynamic state space by regularity has been examined in detail \cite{Ma:2025dee}, including its effects on phase structure and thermodynamic topology \cite{Xia:2026nsp}. This reduction constrains the variations used to calculate response functions. Studies of second-order responses have therefore considered the order of imposing regularity and differentiating thermodynamic potentials \cite{Li:2026ewf}. One prescription uses $\alpha=q^3/M$ to eliminate the coupling before taking the constrained mass derivative at fixed $q,P$. Euclidean and Hamiltonian treatments provide a complementary formulation based on boundary data: the cavity action determines the thermodynamic potential, and magnetic work contributes to an effective temperature when the minimal length is held fixed \cite{Simovic:2023yuv}. These developments connect the choice of independent variables with the boundary conditions that define the ensemble.

Thermodynamic geometry relates local stability to the statistical fluctuations about equilibrium. In a stable ensemble, the quadratic expansion of the thermodynamic potential controls Gaussian fluctuations and defines a local metric on the equilibrium state space \cite{Aman:2003ug,Aman:2015wsa}. The response singularities detected by this geometry depend on the thermodynamic variables and the ensemble, as illustrated by Kerr--Newman black holes \cite{Ruppeiner:2008kd}. Constrained fluctuation theory describes this dependence through the geometry of the allowed submanifolds of the state space \cite{Sahay:2016kex}. The relation between thermodynamic metrics, statistical ensembles and Legendre transformations has also been developed in black-hole chemistry \cite{Ghosh:2023khd}. Contact geometry organizes the first law, equilibrium states and thermodynamic processes within a common phase space \cite{Bravetti:2018rts,Ghosh:2019rsu}. For regular black holes, removing the central singularity constrains mass and charge to a curve in state space, so their fluctuations must be correlated. The stability problem therefore depends both on this restriction and on the quantities held fixed by the bath.

In this paper, we study how the regularity constraint changes fluctuations at fixed pressure $P$ and matter coupling $\alpha$. The Euclidean cavity action supplies the thermal weight at fixed temperature and magnetic potential. We specify the conditional distribution by selecting black-hole configurations that satisfy the regular mass--charge relation, and we examine how its predictions depend on the reference measure. At the same bath parameters and reference state, we compare the constrained second variation with the full grand canonical Hessian and the heat capacity at fixed magnetic potential. Their exact relation identifies the fluctuation direction removed by the constraint. For $p=1/100$, we determine the additional intervals in which the regular states are locally stable although the parent equilibrium is unstable. We also calculate the effect of a finite selection width, the metric for local fluctuations, and the scalar curvature of the Fisher information matrix. The finite-parameter statistical geometry remains regular where the local stiffness vanishes.

\section{The Einstein--NED model and black-hole thermodynamics}
We consider four-dimensional Einstein gravity with a negative cosmological constant, minimally coupled to nonlinear electrodynamics. The matter Lagrangian depends only on the electromagnetic invariant $\mathcal F$. We use the Lorentzian signature $(-,+,+,+)$ and units $G=\hbar=c=k_B=1$. The pressure is $P=-\Lambda/(8\pi)>0$. When $\Lambda$ is varied, the extended first law identifies the asymptotic mass as the thermodynamic enthalpy \cite{Kastor:2009wy,Kubiznak:2016qmn}. The Lorentzian action is
\begin{equation}
 I=\frac{1}{16\pi}\int\dd^4x\sqrt{-g}\left[R-2\Lambda-\mathcal L(\mathcal F)\right],
 \qquad \mathcal F=F_{\mu\nu}F^{\mu\nu},
\end{equation}
with
\begin{equation}
 \mathcal L(\mathcal F)=\frac{12}{\alpha}
 \frac{(\alpha\mathcal F)^{3/2}}{[1+(\alpha\mathcal F)^{3/4}]^2},\qquad\alpha>0.
 \label{eq:lag}
\end{equation}
The function $\mathcal L(\mathcal F)$ specifies the NED model, with a positive coupling $\alpha$ of dimension length squared. 
Varying the action with respect to $g_{\mu\nu}$ and the gauge potential $A_\mu$ gives
\begin{equation}
 G_{\mu\nu}+\Lambda g_{\mu\nu}
 =2\mathcal L_{\mathcal F}F_{\mu\rho}F_\nu{}^\rho
 -\frac12g_{\mu\nu}\mathcal L,
 \qquad \nabla_\mu(\mathcal L_{\mathcal F}F^{\mu\nu})=0,
 \label{eq:field-equations}
\end{equation}
where $\mathcal L_{\mathcal F}=\partial\mathcal L/\partial\mathcal F$. 
The Bianchi identity $\nabla_{[\lambda}F_{\mu\nu]}=0$ is imposed separately.
In Section~\ref{sec:boundary-construction}, we construct the cavity boundary conditions and the reduced Euclidean action.

For the static, spherically symmetric magnetic configuration $F_{\theta\phi}=Q\sin\theta$, 
the physical magnetic charge is $Q=q^2/\sqrt{2\alpha}$. 
The field equations in Eq.~\eqref{eq:field-equations} admit the two-parameter black-hole solution
\begin{align}
 \dd s^2&=-f(r)\dd t^2+\frac{\dd r^2}{f(r)}+r^2\dd\Omega_2^2,\\
 f(r)&=1-\frac{2M}{r}+\frac{2q^6}{\alpha r(r^3+q^3)}+\frac{8\pi Pr^2}{3}.
 \label{eq:lapse}
\end{align}
Here $r_+$ denotes the outer event-horizon radius, and $q>0$ is a length parameter related to the physical magnetic charge $Q$. The asymptotic mass $M$ contains a matter contribution and an independent Schwarzschild integration constant. In the notation of \cite{Fan:2016rih}, the coupling is $\sigma$ and the mass is decomposed as $M_{\rm AMD}=M_{\rm Schwarzschild}+q^3/\sigma$. Our conventions are $\alpha=\sigma$ and $M=M_{\rm AMD}$.

For this magnetic solution, the NED invariant and on-shell matter Lagrangian are $\mathcal F=q^4/(\alpha r^4)$ and
\begin{equation}
 \mathcal L(r)=\frac{12q^6}{\alpha(r^3+q^3)^2}.
\end{equation}
Writing the lapse as $f=1-2\mathfrak m(r)/r+8\pi Pr^2/3$ defines the radial mass function $\mathfrak m(r)=M-q^6/[\alpha(r^3+q^3)]$. The radial Einstein equation then reduces to $\dd\mathfrak m/\dd r=r^2\mathcal L/4$. The same configuration satisfies the angular Einstein equation and the NED field equation. The magnetic potential obtained from the dual NED field agrees with the thermodynamic potential given below.

Solving the outer-horizon equation $f(r_+)=0$ for the asymptotic mass parameter gives the enthalpy of the parent family. The mass and Bekenstein--Hawking entropy are
\begin{equation}
 M(r_+,q;P,\alpha)=\frac{r_+}{2}+\frac{4\pi P r_+^3}{3}+\frac{q^6}{\alpha(r_+^3+q^3)},\qquad S=\pi r_+^2.
 \label{eq:mass}
\end{equation}
The area entropy agrees with the Noether-charge prescription for an Einstein action with minimally coupled matter \cite{Wald:1993nt}.
The Hawking temperature $T_H$ is conjugate to the entropy $S$. The magnetic potential $\Phi$ is conjugate to the charge, the thermodynamic volume $V$ is conjugate to the pressure, and $\mathcal A$ is conjugate to the matter coupling $\alpha$ at fixed physical charge. These quantities are
\begin{align}
 T_H&=\frac{1}{4\pi r_+}+2P r_+-\frac{3q^6r_+}{2\pi\alpha(r_+^3+q^3)^2},\\
 \Phi&=\frac{3q^4(2r_+^3+q^3)}{\sqrt{2\alpha}(r_+^3+q^3)^2},\qquad V=\frac{4\pi r_+^3}{3},\\
 \mathcal A&=\frac{q^6(2r_+^3-q^3)}{4\alpha^2(r_+^3+q^3)^2}.
\end{align}
They satisfy
\begin{align}
 \dd M&=T_H\dd S+\Phi\dd Q+V\dd P+\mathcal A\dd\alpha,\label{eq:firstlaw}\\
 M&=2T_HS+\Phi Q-2PV+2\alpha\mathcal A.\label{eq:smarr}
\end{align}
The coupling conjugate is evaluated at fixed $S,Q,P$, accounting for the relation $Q=q^2/\sqrt{2\alpha}$. All subsequent fluctuation calculations hold $P$ and $\alpha$ fixed.

\subsection{Properties of the matter source}
The nonlinear electromagnetic stress satisfies the weak and null energy conditions. Near the center, its negative pressure supports the regular core. Appendix~\ref{app:empropagation} gives the stress tensor and the characteristic analysis of electromagnetic perturbations \cite{Bronnikov:2022ofk,Moreno:2002gg}. At $p=1/100$, the electromagnetic equations are hyperbolic throughout the exterior of every positive-temperature regular state considered below. The extraordinary transverse characteristic speed approaches $\sqrt2$ times the background light speed in the weak-field region. This property of the matter model and the thermodynamic stiffness provide separate tests: the stability intervals obtained here refer to the selected thermal distribution.

\section{The regular branch and allowed variations}
Metric regularity at the center imposes
\begin{equation}
 C(S,Q)=M(S,Q;P,\alpha)-\frac{q(Q,\alpha)^3}{\alpha}=0.
 \label{eq:constraint}
\end{equation}
The regular lapse is
\begin{equation}
 f_{\reg}(r)=1-\frac{2q^3r^2}{\alpha(r^3+q^3)}+\frac{8\pi Pr^2}{3}
 =1+\left(\frac{8\pi P}{3}-\frac2\alpha\right)r^2+O(r^5).
\end{equation}
The regularity constraint cancels the central Schwarzschild term and yields a curvature-regular metric.
This condition removes the independent Schwarzschild mass. A variation that preserves regularity must therefore correlate the changes in mass and magnetic charge. Energy exchange at fixed $Q,\alpha$ generally takes the state away from the regular branch. A bath at fixed charge and a bath that permits correlated energy and charge exchange consequently probe different variations.

Introduce
\begin{equation}
 x=\frac{r_+}{\sqrt\alpha},\quad p=8\pi P\alpha,\quad
 u=\frac{q^3}{\alpha^{3/2}},\quad m=\frac M{\sqrt\alpha},\quad
 \tau=4\pi\sqrt\alpha T_H.
\end{equation}
The quantities $r_+,q,M,Q$ have dimensions of length, and $\alpha$ has dimensions of length squared. Thus $x,p,u,m,\tau$ are dimensionless. We also use $z=u^{2/3}=\sqrt2Q/\sqrt\alpha$ and $v=\Phi/\sqrt2$. A star denotes evaluation on the regular branch, and a prime denotes $\dd/\dd x$ at fixed $p$. Subscripts on parent thermodynamic functions denote partial derivatives taken before imposing regularity. Each fluctuation problem holds $P,\alpha$ fixed. To study semiclassical scaling, we compare models at fixed $p$ and dimensionless bath parameters as $\alpha$ increases in Planck units.
The parent mass and the regularity curve are
\begin{equation}
 m(x,u)=\frac x2+\frac{px^3}{6}+\frac{u^2}{x^3+u},\qquad
 u_*(x)=\frac{x^3(3+px^2)}{(6-p)x^2-3}.
 \label{eq:udef}
\end{equation}
Defining $d=(6-p)x^2-3$, the temperature and charge derivative on the regular branch become
\begin{align}
 \tau_*(x)&=p\left(1-\frac p6\right)x+\frac{1-p}{x}-\frac{3}{2x^3},\label{eq:taureg}\\
 u_*'(x)&=\frac{18x^5\tau_*}{d^2}.\label{eq:uprime}
\end{align}
We consider the branch with $0<p<6$, $d>0$, and $\tau_*>0$, for which $u_*'>0$. The nonzero coefficients of the regular horizon polynomial have two sign changes. Since the lapse is positive at the center and at infinity, the nonextremal horizon with positive slope is the outer horizon. All sample states below lie on this branch.

Holding $Q$ and $\alpha$ fixed determines $q$, and Eq.~\eqref{eq:constraint} then fixes $M$. Restricting Eq.~\eqref{eq:firstlaw} to the regular branch gives $0=T_H\dd S$, so $\dd S=0$ for $T_H>0$. Equivalently, $C_S=T_H\ne0$ implies that the regular states form a local curve in the parent $(S,Q)$ state space. Fixing $Q$ on this curve leaves isolated states.

\section{Temperature response functions}
The parent temperature is $\tau(x,u)=2m_x/x$. Define
\begin{equation}
 f_T=\left.\partial_x\tau\right|_{u=u_*},\qquad
 g_T=\frac{\dd\tau_*}{\dd x}.
\end{equation}
Then
\begin{equation}
 g_T-f_T=\left.\tau_u\right|_*u_*',\label{eq:commutator}
\end{equation}
with explicit formulas
\begin{align}
 g_T&=p(1-p/6)-\frac{1-p}{x^2}+\frac9{2x^4},\\
 f_T&=-\frac{27+(-45+27p)x^2+(6-30p+9p^2)x^4+(-6p-5p^2+p^3)x^6}{6x^6}.
\end{align}
The corresponding temperature responses are
\begin{equation}
 \frac{C_{\rm frozen}}{\pi\alpha}=\frac{2x\tau_*}{f_T},\qquad
 \frac{C_{\rm path}}{\pi\alpha}=\frac{2x\tau_*}{g_T}.
 \label{eq:capacities}
\end{equation}
The quantity $C_{\rm frozen}$ is the heat capacity of the parent family at fixed charge, evaluated at a regular state. The response $C_{\rm path}=T_H(\dd S/\dd T_H)$ is evaluated along the regular branch, where the entropy and magnetic charge vary together.

The magnetic work also contributes when the mass is differentiated along the regular branch:
\begin{equation}
 \frac{\dd M_*/\dd S}{T_H}=\frac{36x^4}{d^2}>1.
 \label{eq:effectiveT}
\end{equation}
The contribution beyond the Hawking temperature comes from charge work. To compare with the effective temperature $\widetilde T$ in \cite{Simovic:2023yuv}, let $l$ denote the minimal length used there. Setting $\alpha=2l^2$ and $\Lambda=-8\pi P$ gives
\begin{equation}
 \frac{\widetilde T}{T_H}
 =\left[1-\frac{l^2}{r_+^2}\left(1-\frac{\Lambda r_+^2}{3}\right)\right]^{-2}
 =\frac{36x^4}{d^2}.
\end{equation}
The effective temperature at fixed $l,P$ therefore agrees with $\dd M_*/\dd S$. In the potential $M_*-T_BS$, the induced charge work is included in the quantity conjugate to entropy. Our bath potential includes the magnetic term $-\Phi_BQ_*$ explicitly. In the next section, we derive this term from the cavity boundary action \cite{Simovic:2023yuv}.

\section{Conditional ensemble at fixed bath parameters}
\input{sections/boundary-construction.tex}

\subsection{Conditional distribution and equilibrium conditions}
The parent ensemble allows independent fluctuations of mass and magnetic charge in a bath at fixed $T_B$ and $\Phi_B$, with a thermal weight determined by the boundary action in Section~\ref{sec:boundary-construction}. Selecting regular configurations ties these fluctuations together along the mass--charge curve where the central Schwarzschild term vanishes.

To implement this selection, we express the conserved quantities as $m=M/\sqrt\alpha$ and $z=\sqrt2Q/\sqrt\alpha$, choose the reference measure $\dd m\,\dd z$, and retain configurations with $|c|<\varepsilon$, where $c=m-z^{3/2}$. The corresponding window and normalization are
\begin{equation}
 W_\varepsilon(c)=\frac{\boldsymbol{1}_{|c|<\varepsilon}}{2\varepsilon},\qquad
 Z_\varepsilon=\int_{\mathcal D_{\rm out}}\dd m\,\dd z\,
 W_\varepsilon(c)e^{S(m,z)-bm+\eta z}.
 \label{eq:selection}
\end{equation}
Normalizing this weight gives the conditional distribution of the selected configurations, with the constant $1/(2\varepsilon)$ canceling in averages and making the limit $W_\varepsilon\to\delta(c)$ explicit. This protocol specifies the additional statistical restriction together with its resolution in $c$. At fixed $P$ and $\alpha$, the zero-width limit defines
\begin{equation}
 Z_c=\int_{\mathcal D_{\rm out}}\dd m\,\dd z\,
 \delta(m-z^{3/2})\exp\left[S(m,z)-b m+\eta z\right],
 \quad b=\frac{\sqrt\alpha}{T_B}>0,\quad
 \eta=\frac{\Phi_B\sqrt\alpha}{\sqrt2T_B}.
 \label{eq:partition}
\end{equation}
Here $Z_c$ normalizes the conditional distribution, $\mathcal D_{\rm out}$ is the domain of nonextremal outer-horizon states, and $b,\eta$ are the dimensionless parameters conjugate to mass and charge. The entropy is evaluated from the horizon area on this branch. Integrating the delta function over $m$ gives a unit Jacobian. Since $z_*(x)=u_*(x)^{2/3}$ is strictly increasing for $T_H>0$, Eq.~\eqref{eq:partition} becomes
\begin{equation}
 Z_c=\int_{x_e}^{\infty}\dd x\,z_*'(x)
 \exp\left[\pi\alpha x^2-bu_*(x)+\eta z_*(x)\right],
 \qquad x_e^2=\frac{3}{1-p+\sqrt{1+4p}}.
 \label{eq:reducedZ}
\end{equation}
At fixed $\alpha$, $\dd m\,\dd z=(\sqrt2/\alpha)\dd M\,\dd Q$, so the constant scale factor cancels in normalized expectations. The selected variable $c$ fixes the transverse resolution: a window of constant width in $a(x)c$ would instead induce a factor $1/|a(x)|$ on the curve. The reference measure and selection rule are therefore part of the statistical model.

A coordinate change preserves the model when its Jacobian is retained. At fixed $P,\alpha$, the first law gives
\begin{equation}
 \dd m\,\dd z=\frac{\sqrt2}{\alpha}T_H\,\dd S\,\dd Q.
 \label{eq:measure-jacobian}
\end{equation}
Choosing a flat measure in $(S,Q)$ with the same $\delta(c)$ instead defines another model, whose induced density is proportional to $\mu/\tau_*$, where $\mu=z_*'$. A flat measure in $x$ gives unit reference density. These choices give different finite-$\alpha$ moments and positions of the density maximum. In the interior they are positive and independent of the bath parameters; the leading second variation and the Fisher rank established below are common to all three choices. We use $\mu=z_*'$ for the explicit conditional distribution.

Equation~\eqref{eq:reducedZ} gives the normalized weight
\begin{equation}
 \rho(x)\dd x=\frac{\mu(x)}{Z_c}
 \exp\left[S(x)-\frac{M_*(x)-\Phi_BQ_*(x)}{T_B}\right]\dd x,
 \label{eq:weight}
\end{equation}
where $\mu=z_*'$. Both bath parameters remain fixed during a fluctuation. At fixed dimensionless bath parameters, the exponent is proportional to $\alpha$ in Planck units, whereas $\log\mu$ is of order unity at an interior reference state. The Hessian criterion below therefore determines stability at leading semiclassical order. At finite $\alpha$, the position of the density maximum also depends on the measure.
The lower endpoint $x_e$ is the extremal horizon radius in units of $\sqrt\alpha$. The probability density is denoted by $\rho$, and the matter energy density by $\epsilon$.

Replacing $\mu$ by $\mu w_\alpha$ preserves the leading local criterion if $w_\alpha>0$ and $\partial_x^j\log w_\alpha=o(\alpha)$ for $j=0,1,2$, uniformly near a nondegenerate interior saddle. If the logarithmic derivatives are bounded, the position of the density maximum shifts by $O(\alpha^{-1})$. In the coordinate $x$, the exact curvature of the negative logarithm of the density is
\begin{equation}
 [-\log\rho(x)]''=b\,\omega_*''(x)-[\log(\mu w_\alpha)]''(x).
 \label{eq:measurecurvature}
\end{equation}
At common equilibrium, $\omega_*''=K$. Thus $bK$ gives the leading curvature of the negative logarithm of the density, while the derivatives of the reference density give the correction at finite $\alpha$. This expansion applies near a nondegenerate interior saddle with a smooth positive measure.
Suppose a single stable interior saddle $x_0$ with $K>0$ dominates the integral, and the smooth positive factor $w_\alpha$ has bounded logarithmic derivatives. Then
\begin{equation}
 x_{\rm mode}-x_0=\frac{[\partial_x\log(\mu w_\alpha)]_{x_0}}{bK}
 +O(\alpha^{-2}),\qquad
 \sigma_x=\frac{1}{\sqrt{bK}}\,[1+O(\alpha^{-1})].
\end{equation}
Here $x_{\rm mode}$ is the position of the density maximum and $\sigma_x$ is the fluctuation width. At fixed $p,\tau_B,v_B$, the parameter $b$ is proportional to $\alpha$. The ratio of the shift due to the measure to the fluctuation width is therefore $O(\alpha^{-1/2})$.

For $0<p<6$, finite $\alpha>0$, $b>0$ and finite real $\eta$, the conditional partition function is finite and positive. All polynomial moments of $x$, $m$ and $z$ are finite, and $Z_c$ is real analytic in the bath parameters throughout this domain.
At large radius, the mass grows cubically, while the entropy and charge grow quadratically. The positive inverse temperature therefore makes the integrand decay at infinity. At the lower endpoint, the induced measure vanishes linearly and the exponent remains finite. Appendix~\ref{app:analytic} gives uniform bounds in complex neighborhoods of the bath parameters and justifies differentiation of arbitrary moments under the integral.
At finite $\alpha$, the partition function remains analytic at an isolated zero of $K$. The coefficient $K$ describes the local second variation, while the normalized distribution determines statistical averages over the full state domain.
The ensemble also determines the fluctuation contribution to logarithmic entropy corrections \cite{Ghosh:2021uxg,Ghosh:2023psh}.
The partition function determines the ensemble averages:
\begin{equation}
 \langle M\rangle=-\sqrt\alpha\,\partial_b\log Z_c,\qquad
 \langle Q\rangle=\sqrt{\alpha/2}\,\partial_\eta\log Z_c,\qquad
 {\rm Var}(M)=\alpha\,\partial_b^2\log Z_c.
\end{equation}
Angle brackets denote averages with the normalized conditional weight. Each derivative holds the other bath parameter, $p$, and $\alpha$ fixed. These averages and variances describe the energy and charge response within the chosen black-hole sector. For a reference measure and selection rule independent of the bath parameters, the exact thermal response at fixed magnetic potential obeys
\begin{equation}
 \left.\frac{\partial\langle M-\Phi_BQ\rangle}{\partial T_B}\right|_{\Phi_B}
 =\frac{\operatorname{Var}(M-\Phi_BQ)}{T_B^2}\ge0.
 \label{eq:exact-response}
\end{equation}
This response follows from the full normalized distribution. The local Hessian tests the quadratic cost about an individual stationary state.

At each reference state $x_0$, we set $T_B=T_H(x_0)$ and $\Phi_B=\Phi(x_0)$. The bath and black hole are then in both thermal and magnetic equilibrium, and the reference state is also an equilibrium of the parent family. We call this common equilibrium. The bath parameters are held fixed during a local variation about each reference state.

With $z=u^{2/3}=\sqrt2 Q/\sqrt\alpha$, $\tau_B=4\pi\sqrt\alpha T_B$, and $v_B=\Phi_B/\sqrt2$, the dimensionless bath potential $\omega=(M-T_BS-\Phi_BQ)/\sqrt\alpha$ is
\begin{equation}
 \omega(x,u)=m(x,u)-\frac{\tau_Bx^2}{4}-v_Bz(u),\qquad
 v(x,u)=\frac32u^{1/3}m_u.
 \label{eq:omega}
\end{equation}
At $\tau_B=\tau$ and $v_B=v$, both first derivatives of the parent potential vanish.

\subsection{The constrained Hessian and its pullback}
Let $X^i$ denote the independent thermodynamic variables of the parent family, $x^a$ coordinates on the allowed states, and $C^A(X)=0$ the constraints. The Jacobian $J^i{}_a=\partial_aX^i$ maps allowed displacements to variations of the parent variables. For the full bath potential $\Psi$, the chain rule gives
\begin{equation}
 \partial_a\partial_b(\Psi\circ X)
 =J^i{}_a\Psi_{,ij}J^j{}_b+\Psi_{,i}\partial_a\partial_bX^i.
\end{equation}
If constrained equilibrium satisfies $\nabla\Psi=\lambda_A\nabla C^A$, differentiating the constraints twice yields
\begin{equation}
 H_{\rm con}=J^{\mathsf T}\left(H_\Psi-\sum_A\lambda_AH_{C^A}\right)J.
 \label{eq:lagrange}
\end{equation}
Here $H$ denotes the Hessian in the stated variables, and $\lambda_A$ are the Lagrange multipliers associated with the constraints. Their contribution in Eq.~\eqref{eq:lagrange} accounts for the generalized forces that maintain constrained equilibrium.

At common equilibrium, the vanishing gradient of $M-T_BS-\Phi_BQ$ allows us to set $\lambda_A=0$ in Eq.~\eqref{eq:lagrange}. Since the bath terms are linear in the natural variables $(S,Q)$, the parent Hessian reduces to $H_M$, whose pullback gives the constrained second variation. Evaluating this variation along the regular curve includes the bath contributions $-T_BS_*''-\Phi_BQ_*''$ together with $M_*''$. For equilibria that are stationary only under constrained variations, the multipliers in Eq.~\eqref{eq:lagrange} account for the force that maintains the constraint.
The Weinhold metric is defined by the mass Hessian, $g^{\rm W}=M_{,ij}\dd X^i\dd X^j$, in the natural variables $X=(S,Q)$ at fixed $P,\alpha$. Its pullback $\iota^*g^{\rm W}$ to the regular curve is
\begin{equation}
 \iota^*g^{\rm W}=\sqrt\alpha K\,\dd x^2,\qquad
 M_*''=\sqrt\alpha K+T_HS_*''+\Phi Q_*''.
 \label{eq:weinhold}
\end{equation}
The last two terms account for the thermal and magnetic work associated with the curved path in $(S,Q)$. Subtracting these bath terms from the second derivative of the mass gives the restoring coefficient at fixed bath parameters.

\subsection{Local stability coefficient}
At common equilibrium, the Hessian of Eq.~\eqref{eq:omega} in the nonlinear coordinates $(x,u)$ is
\begin{equation}
 H_\omega=\begin{pmatrix}
 m_{xx}-m_x/x&m_{xu}\\
 m_{xu}&m_{uu}+m_u/(3u)
 \end{pmatrix}.
 \label{eq:hessian}
\end{equation}
The term $m_u/(3u)$ follows from the nonlinear charge coordinate $z=u^{2/3}$.

The tangent vector $j=(1,u_*')^{\mathsf T}$ describes a change in radius accompanied by the charge variation required by regularity. We define the dimensionless stiffness along the regular branch as $K=j^{\mathsf T}H_\omega j$. To quadratic order, the physical bath potential changes by $\sqrt\alpha K(\delta x)^2/2$. Direct calculation gives
\begin{equation}
 K(x,p)=\frac{3N_K(x,p)}{x[(6-p)x^2-3]^3},\label{eq:K}
\end{equation}
where
\begin{align}
 N_K={}&36+(24p-129)x^2+(156-25p+4p^2)x^4\nonumber\\
 &+(-36-48p+9p^2)x^6+p(p-6)^2x^8.
 \label{eq:polynomial}
\end{align}
An equivalent expression separating the thermal and magnetic contributions is
\begin{equation}
 K=\frac{x}{2}g_T+v_*'z_*'.\label{eq:work}
\end{equation}
This expression follows by differentiating the restricted first law $u_*'=\tau_*x/2+v_*z_*'$ and subtracting the terms at fixed bath parameters. The second term in Eq.~\eqref{eq:work} gives the magnetic contribution to the restoring force. At common equilibrium, $K>0$ gives local stability, and $K=0$ marks a marginal second variation.

To isolate the effect of regularity, we compare with the parent grand canonical ensemble at the same state and bath parameters. Its charge coefficient is
\begin{equation}
 h_{uu}=\frac{2x^6}{(x^3+u)^3}
 +\frac{2x^3+u}{3(x^3+u)^2}>0.
 \label{eq:charge-coefficient}
\end{equation}
Minimizing the parent quadratic form over the charge displacement at fixed $\delta x$ gives the Schur complement
\begin{equation}
 K_\Phi=h_{xx}-\frac{h_{xu}^2}{h_{uu}},\qquad
 \left.\frac{\partial\tau}{\partial x}\right|_v=\frac{2K_\Phi}{x},\qquad
 \frac{C_\Phi}{\pi\alpha}=\frac{x^2\tau_*}{K_\Phi}.
 \label{eq:parent-potential}
\end{equation}
Here $C_\Phi=T_H(\partial S/\partial T_H)_\Phi$ is the parent heat capacity at fixed magnetic potential, evaluated on the regular branch. Since $h_{uu}>0$, the full parent Hessian is positive definite precisely when $K_\Phi>0$.

Completing the square gives the exact relation
\begin{equation}
 K=K_\Phi+h_{uu}\left(u_*'+\frac{h_{xu}}{h_{uu}}\right)^2.
 \label{eq:constraint-comparison}
\end{equation}
The parent quadratic form is smallest along $\delta u=-h_{xu}\delta x/h_{uu}$, whereas regularity requires $\delta u=u_*'\delta x$. The squared term measures the difference between these directions. Thus conditioning can leave a positive quadratic cost on the regular curve when the parent Hessian has an unstable direction. Every state with $K<0$ also has $K_\Phi<0$. This comparison holds the ensemble and reference state fixed while identifying the change caused by the regularity restriction.

\subsection{Equilibrium with general bath parameters}
For general bath parameters, equilibrium requires the thermal and magnetic contributions to balance along the regular branch. Differentiating the restricted potential gives
\begin{equation}
 0=\omega_*'=\frac{x}{2}(\tau_*-\tau_B)+(v_*-v_B)z_*'.
\end{equation}
A difference between the bath and black-hole temperatures can therefore be balanced by magnetic work along the allowed displacement. At such a stationary point, the restoring coefficient is
\begin{equation}
 K_{\rm con}=\omega_*''
 =K+(v_*-v_B)\left(z_*''-\frac{z_*'}{x}\right).
 \label{eq:generalbath}
\end{equation}
The second term is the contribution from the constraint force for this black-hole family. Matching the magnetic potential of the bath to that of the black hole recovers the common-equilibrium coefficient $K$. The numerical stability intervals below refer to baths that satisfy both matching conditions.

\section{Finite penalties for departures from regularity}
The additional Schwarzschild mass measures departures from the regular branch:
\begin{equation}
 c=\frac{M-q^3/\alpha}{\sqrt\alpha},\qquad
 f(r)=f_{\rm reg}(r)-\frac{2\sqrt\alpha c}{r}.
\end{equation}
The variable $c$ measures the coefficient of the central Schwarzschild term, and $c=0$ selects the regular family. Along this family, changes in mass and charge are correlated. At fixed $q,\alpha$ and $r>0$, the electromagnetic stress tensor is independent of the additional mass.
The relation $c=m(x,u)-u$ defines a coordinate transverse to the regular branch. Writing $A(x)=x/2+px^3/6$, we can invert it locally as
\begin{equation}
 u(x,c)=\frac{x^3[A(x)-c]}{x^3-A(x)+c},\qquad
 u(x,0)=u_*(x),\qquad
 u_c(x,0)=-\frac{36x^4}{d^2}.
 \label{eq:normalchart}
\end{equation}
The coordinates $(x,c)$ are nonsingular at an interior point of the physical branch. A smooth version of the selection in Eq.~\eqref{eq:selection} assigns the Gaussian weight
\begin{equation}
 W_\kappa(c)=\sqrt{\frac{b\kappa}{2\pi}}\,
 e^{-b\kappa c^2/2},\qquad
 \varepsilon_\kappa^2=\frac{1}{b\kappa},\qquad \kappa>0.
 \label{eq:gaussian-selection}
\end{equation}
At a fixed bath, $\varepsilon_\kappa$ is the resolution in the additional mass. Multiplying the thermal weight by this filter adds $\kappa c^2/2$ to $\omega$. It provides an explicit statistical prescription for admitting departures from regularity; the bulk Einstein--NED action continues to supply the unfiltered thermal weight. The case $\kappa=0$ corresponds to removing the filter. At common equilibrium, the Hessian in $(x,c)$ is
\begin{equation}
 H_\kappa=\begin{pmatrix}K&B\\B&D+\kappa\end{pmatrix},\quad
 B=u_c(h_{xu}+h_{uu}u_*'),\quad D=u_c^2h_{uu},
 \label{eq:softH}
\end{equation}
The entries $h_{ij}$ are given in Eq.~\eqref{eq:hessian} and evaluated on the regular curve. The coefficient $B$ couples displacements along the regular branch to fluctuations of the additional mass. The coefficient $D$ describes the restoring force for this mass at fixed $x$, while $\kappa$ controls the penalty. The auxiliary function $A(x)$ in Eq.~\eqref{eq:normalchart} is the dimensionless mass of the uncharged black hole with the same horizon radius. The coefficient for transverse fluctuations is positive by Eq.~\eqref{eq:charge-coefficient}.
The finite-penalty Gaussian model is locally stable if and only if
\begin{equation}
 K>0,\qquad D+\kappa>\frac{B^2}{K}.
\end{equation}
Integrating over the transverse fluctuation gives the effective stiffness along the regular branch:
\begin{equation}
 K_{\rm eff}(\kappa)=K-\frac{B^2}{D+\kappa},\qquad
 \lim_{\kappa\to\infty}K_{\rm eff}=K.
 \label{eq:schur}
\end{equation}
At zero penalty, $K_{\rm eff}(0)=K_\Phi$. Increasing $\kappa$ therefore interpolates between the parent coefficient and the stiffness on the regular curve. For a state with $K>0>K_\Phi$, the threshold is $\kappa>B^2/K-D=-DK_\Phi/K$.
These stability conditions follow from positivity of the two principal minors. Equivalently, the quadratic form can be written as
\begin{equation}
 (D+\kappa)\left(\delta c+\frac{B\delta x}{D+\kappa}\right)^2
 +\left(K-\frac{B^2}{D+\kappa}\right)(\delta x)^2.
\end{equation}
Gaussian integration over the first squared term gives Eq.~\eqref{eq:schur}. Within the quadratic approximation, the radius variance is $\langle\delta x^2\rangle=1/(bK_{\rm eff})$.
For $K>0$, a sufficiently large finite penalty makes the local quadratic form positive definite. Along $\delta c=0$, its coefficient remains $K$ for every penalty strength. The filter in Eq.~\eqref{eq:gaussian-selection} converges to $\delta(c)$ on compact coordinate neighborhoods as $\kappa\to\infty$ at fixed $b$. Since $c=m-z^{3/2}$, the Jacobian for integration over $c$ at fixed $z$ is unity. Thus increasing the penalty continuously suppresses fluctuations of the additional mass and recovers exact regularity.

\section{Response functions and local stability boundaries}
At $p=1/100$ and $x=2$, $d=524/25>0$ and
\begin{equation}
 \tau_* =\frac{614}{1875},\qquad f_T=\frac{7883}{46875},\qquad
 g_T=\frac{82}{1875}.
\end{equation}
The two responses introduced in Section~4 are positive:
\begin{equation}
 \frac{C_{\rm frozen}}{\pi\alpha}=\frac{61400}{7883},\qquad
 \frac{C_{\rm path}}{\pi\alpha}=\frac{1228}{41}.
\end{equation}
At the same state, the parent response at fixed magnetic potential and the two stiffness coefficients are
\begin{equation}
 \frac{C_\Phi}{\pi\alpha}=-\frac{118801632}{17209775},\qquad
 K_\Phi=-\frac{688391}{3627900},\qquad
 K=-\frac{84171}{2248091}.
 \label{eq:counterexample}
\end{equation}
The parent grand canonical equilibrium and its regular restriction are both locally unstable. The positive fixed-charge and path responses probe different allowed variations, as their definitions show.

The effect of the regularity constraint is seen directly at the same pressure and $x=3/2$, where
\begin{equation}
 K_\Phi=-\frac{1434083773}{6985701600}<0,\qquad
 K=\frac{3653755129}{16358386638}>0.
 \label{eq:stabilized-state}
\end{equation}
Although the parent Hessian has one negative direction, the regular tangent has positive stiffness. The unstable parent fluctuation changes both the horizon radius and the additional Schwarzschild mass; fixing the latter to zero leaves correlated mass and charge fluctuations with a positive quadratic cost along the regular curve. Equation~\eqref{eq:constraint-comparison} quantifies this stabilization, while the finite-penalty model becomes locally stable once $\kappa>B^2/K-D$.

At this pressure, the positive-temperature outer branch begins at $x_{\rm ext}\simeq1.22175404269$. Table~\ref{tab:roots} lists the physical zeros of the response slopes and stiffness coefficients. The fixed-charge slope has another positive root near $0.811481$, where the temperature is negative. The numerator of $K$ is a quartic in $y=x^2$ with exactly two simple positive roots, lying in $86/25<y<69/20$ and $2431/25<y<389/4$. Both are physical because $0<x_{\rm ext}^2<3/2$. The parent coefficient $K_\Phi$ has one physical zero.

\begin{table}[ht]
\centering
\begin{tabular}{lll}
\toprule
Diagnostic & First physical root & Second physical root\\
\midrule
$f_T=0$ & 2.81279326421 & 9.25532290783\\
$g_T=0$ & 2.18527356218 & 9.71544414412\\
$K=0$ & 1.85602369481 & 9.86120575851\\
$K_\Phi=0$ & 9.93248081461 & ---\\
\bottomrule
\end{tabular}
\caption{Response poles and local stability boundaries at $p=0.01$. The first two rows give poles of the fixed-charge and path responses. The last two rows give the boundaries for the regular restriction and the parent grand canonical equilibrium, respectively.}
\label{tab:roots}
\end{table}

The regular restriction is locally stable for $x_{\rm ext}<x<1.85602369\ldots$ and $x>9.86120576\ldots$. The parent grand canonical equilibrium is stable for $x>9.93248081\ldots$. Conditioning therefore adds two stable intervals,
\begin{equation}
 (x_{\rm ext},1.85602369\ldots),\qquad
 (9.86120576\ldots,9.93248081\ldots).
 \label{eq:extra-intervals}
\end{equation}
The comparison at each reference state uses the same bath for the parent and constrained variations.

\begin{figure}[ht]
\centering
\includegraphics[width=\linewidth]{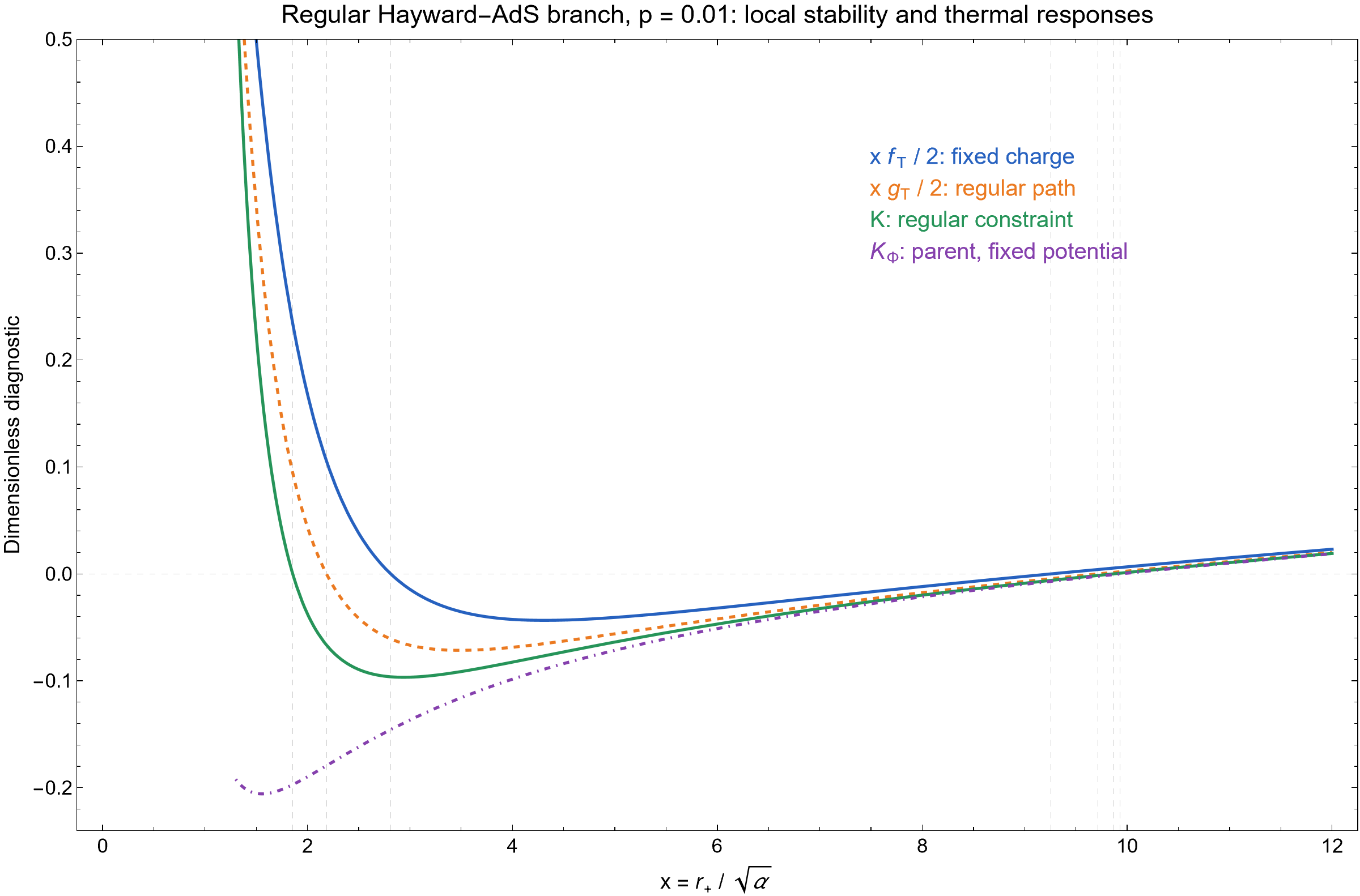}
\caption{The fixed-charge and path temperature slopes, multiplied by the positive factor $x/2$, together with the regular stiffness $K$ and parent coefficient $K_\Phi$ at $p=0.01$. Vertical lines mark the seven boundaries in Table~\ref{tab:roots}. Positive $K$ with negative $K_\Phi$ identifies local stabilization by the regularity constraint.}
\label{fig:diagnostics}
\end{figure}

The first and second roots of $g_T$ are a local maximum and minimum of the Hawking temperature along the regular branch. The roots of $f_T$ give the fixed-charge heat-capacity poles. Together with the two stability tests, the seven boundaries obey
\begin{equation}
 1.8560<2.1853<2.8128<9.2553<9.7154<9.8612<9.9325.
\end{equation}
All four fixed-charge and path-response poles lie in the interval where $K<0$. These simple, separated roots lie away from extremality, so the ordering persists for pressures in an open neighborhood of $p=1/100$. Figure~\ref{fig:diagnostics} displays all four diagnostics. Their different zeros distinguish thermal response singularities, parent stability, and the change produced by regularity. This local analysis complements the pressure--volume description of charged AdS thermodynamics \cite{Kubiznak:2012wp}.

\section{Fluctuation metric and response to bath parameters}
At a stable common equilibrium, the leading Gaussian approximation to Eq.~\eqref{eq:weight} defines the fluctuation metric
\begin{equation}
 \dd s_{\rm fluc}^2=\frac{4\pi\alpha}{\tau_*}K(x)\dd x^2.
 \label{eq:metric}
\end{equation}
For $K>0$ and sufficiently small fluctuations, the radius variance is
\begin{equation}
 \left\langle(\delta x)^2\right\rangle_{\rm Gauss}
 =\frac{\tau_*}{4\pi\alpha K}.
\end{equation}
The Gaussian variance increases as $K\to0^+$, indicating enhanced radius fluctuations as the restoring force becomes marginal.
The line element measures the quadratic suppression of a radius fluctuation by the Boltzmann weight. It is obtained by dividing the restricted mass Hessian in Eq.~\eqref{eq:weinhold} by the bath temperature $T_B$.

Where the one-dimensional state metric is nondegenerate, its intrinsic Riemann tensor and scalar curvature vanish. The metric degenerates at $K=0$. Varying the two bath parameters defines a two-dimensional family of probability distributions, with the statistical geometry described below.

\subsection{Fisher information for the bath parameters}
Let $\lambda^1=-b$, $\lambda^2=\eta$ and $E=(u_*,z_*)$. Equation~\eqref{eq:reducedZ} is an exponential family: its logarithmic weight depends linearly on the parameters $\lambda^a$. All its distributions have the same one-dimensional state support. The Fisher information matrix is
\begin{equation}
 G_{ab}=\partial_a\partial_b\log Z_c
 =\langle E_aE_b\rangle-\langle E_a\rangle\langle E_b\rangle.
 \label{eq:fisher}
\end{equation}
This is the standard Fisher information matrix of an exponential family \cite{Nielsen:2009ExponentialFamilies}. The entropy and reference measure are independent of the bath parameters, and Appendix~\ref{app:analytic} justifies differentiation under the integral. Since no nonzero linear combination of $u$ and $u^{2/3}$ is constant on an interval, the matrix is positive definite for finite $\alpha>0$, $b>0$ and finite $\eta$. Appendix~\ref{app:fisher} gives the proof.

The family of distributions has two independent bath parameters and one-dimensional state support. Its Fisher matrix remains nonsingular at finite bath parameters corresponding to $K=0$, where the local state metric degenerates.
The observables $E_1$ and $E_2$ are the scaled mass and charge. Their mean values satisfy
\begin{equation}
 \frac{\partial\langle E_a\rangle}{\partial\lambda^b}=G_{ab}.
\end{equation}
Thus $G$ gives the changes in mean mass and charge as the bath parameters $\lambda^a$ vary. Near a single dominant stable saddle, $G_{ab}=E_a'E_b'/(bK)+O(\alpha^{-2})$ for smooth bounded reference factors. The leading term has rank one because the dominant fluctuation follows a single direction in which mass and charge vary together. The exact covariance matrix has rank two. These rank statements hold for any source-independent reference density that is positive on an interval and has finite moments. Changing that density changes the matrix entries while preserving strict positive definiteness.

\subsection{Scalar curvature of the Fisher metric}
Let $\psi=\log Z_c$, and use commas for derivatives with respect to $\lambda^a$. The third derivatives are the third joint cumulants of $E=(u_*,z_*)$,
\begin{equation}
 \psi_{,abc}=\langle(E_a-\langle E_a\rangle)
 (E_b-\langle E_b\rangle)(E_c-\langle E_c\rangle)\rangle.
\end{equation}
For this two-dimensional Hessian metric, the scalar curvature is
\begin{equation}
 R_F=-\frac{1}{2(\det G)^2}
 \begin{vmatrix}
 \psi_{,11}&\psi_{,12}&\psi_{,22}\\
 \psi_{,111}&\psi_{,112}&\psi_{,122}\\
 \psi_{,112}&\psi_{,122}&\psi_{,222}
 \end{vmatrix}.
 \label{eq:fisher-curvature}
\end{equation}
We use the Riemann-tensor convention in which the two-parameter normal family has scalar curvature $-1$. Equation~\eqref{eq:fisher-curvature} expresses $R_F$ entirely through mass--charge covariances and third cumulants, all obtained by differentiating the one-dimensional integral in Eq.~\eqref{eq:reducedZ}.

At fixed finite $\alpha$, the numerator is real analytic in $b>0$ and finite $\eta$, and $\det G>0$. The scalar curvature is consequently finite and real analytic throughout this domain. In particular, if $x_c$ is a zero of $K$ and the bath parameters follow the smooth matching curve near $x_c$, then
\begin{equation}
 R_F(b(x),\eta(x))=R_F(b(x_c),\eta(x_c))+O(x-x_c).
 \label{eq:fisher-marginality}
\end{equation}
At $K=0$, the quadratic restoring term about the matched state vanishes, so a Gaussian approximation about that state no longer controls its fluctuations. The full conditional distribution still includes the rest of the regular branch, with moments and Fisher curvature that vary smoothly at finite $\alpha$ and finite bath parameters. The same conclusion holds for the alternative positive reference measures discussed in Section~5.2, using the endpoint bounds in Appendix~\ref{app:analytic}. For the measure $\mu=z_*'$, direct integration at $\alpha=1$ and $p=1/100$ gives $R_F\simeq-1.000288$ and $R_F\simeq-3.223908$ at the baths matched to the first and second zeros of $K$, respectively. Both values vary smoothly across the corresponding boundary.

\section{Discussion and conclusions}
We have studied how the regular mass--charge relation changes the local stability and fluctuations of Hayward--AdS black holes at fixed pressure and matter coupling. The Euclidean action in a spherical cavity determines the thermal weight at fixed temperature and magnetic potential, while selecting configurations in a narrow window around the regular mass--charge relation defines the conditional distribution. Its reference measure and selection width specify the statistical model. For the measure used here, the partition function is normalizable and analytic in the bath parameters, and all polynomial moments are finite.

The comparison with the full parent grand canonical Hessian isolates the effect of regularity. The exact identity $K=K_\Phi+h_{uu}(u_*'+h_{xu}/h_{uu})^2$ relates the constrained stiffness to the parent heat capacity at fixed magnetic potential. Requiring the core to remain regular correlates mass and charge fluctuations and can therefore make a state locally stable when independent fluctuations of these quantities would be unstable. At $p=1/100$, this occurs on the two intervals in Eq.~\eqref{eq:extra-intervals}. The state $x=3/2$ gives an exact example. The comparison at $x=2$ separates the fixed-charge and path responses from these stability tests; both the parent and constrained grand canonical variations are unstable there.

A Gaussian selection with finite resolution gives the effective coefficient $K-B^2/(D+\kappa)$. Integrating out the additional mass fluctuation reduces the stiffness, while increasing the selection strength recovers the strictly regular result. This construction provides a continuous statistical comparison between independent parent variations and fluctuations confined to the regular curve.

The local fluctuation metric measures the quadratic cost of a displacement along that curve. The Fisher metric instead describes changes in the full distribution under variations of the two bath parameters. Its exact covariance matrix is positive definite, and its scalar curvature is finite and analytic at finite parameters, including those corresponding to $K=0$. These conclusions hold for a class of positive, source-independent reference measures, whereas finite-$\alpha$ moments and density maxima depend on the chosen measure. The full distribution therefore changes smoothly through a boundary at which the local Gaussian description becomes marginal, connecting the allowed mass--charge variations with both local stability and the statistical response to the bath.

\section*{Acknowledgments}
The author acknowledges the assistance of artificial intelligence (AI) tools with calculations and grammar checking during the preparation of this manuscript.

\appendix
\section{Differentiation of the restricted potential}
Set $\omega_*(x)=u_*(x)-\tau_Bx^2/4-v_Bz_*(x)$. At a reference state obeying $\tau_B=\tau_*$ and $v_B=v_*$,
\begin{equation}
 \omega_*''=u_*''-\frac{\tau_*}{2}-v_*z_*''.
\end{equation}
The restricted first law gives
\begin{equation}
 u_*''=\frac{x}{2}\tau_*'+\frac{\tau_*}{2}+v_*'z_*'+v_*z_*''.
\end{equation}
Subtracting these expressions gives Eq.~\eqref{eq:work}. The bath parameters are held fixed throughout the differentiation; their equilibrium values are inserted after taking the derivatives.

\section{A nonzero-multiplier example}
A simple example illustrates the multiplier contribution in Eq.~\eqref{eq:lagrange}. Let $C=y-x^2$ and $\Psi=y+x^2$. At the constrained equilibrium $(0,0)$, $\nabla\Psi=\nabla C$, so $\lambda=1$. The restricted potential is $2x^2$, with second derivative $4$. Pulling back $H_\Psi$ alone gives $2$, while including the constraint term gives $J^{\mathsf T}(H_\Psi-H_C)J=4$. The multiplier term accounts for the curvature of the constraint. In the common equilibrium considered in the main text, this multiplier vanishes.

\section{Uniform source bounds and analyticity}\label{app:analytic}
Fix $0<p<6$, finite $\alpha>0$, and a real source point $(b_0,\eta_0)$ with $b_0>0$. Choose a complex polydisc $|b-b_0|<b_0/2$, $|\eta-\eta_0|<R$, with finite $R$. On its closure, $\operatorname{Re}b\ge b_0/2$ and $|\eta|\le|\eta_0|+R$. Writing $a=p/(6-p)>0$, the asymptotic expansions at large $x$ are $u_*=ax^3+O(x)$, $z_*=a^{2/3}x^2+O(1)$ and $\mu=2a^{2/3}x+O(x^{-1})$. Hence, for sufficiently large $x$, $u_*\ge ax^3/2$, $z_*\le Cx^2$, and $|\mu|\le Cx$. With constants depending on the chosen source neighborhood,
\begin{equation}
 \operatorname{Re}[\pi\alpha x^2-bu_*+\eta z_*]
 \le-\frac{b_0a}{4}x^3+C_1x^2
 \le-\frac{b_0a}{8}x^3
 \quad (x\ge X).
\end{equation}
Taking the derivatives $\partial_b^k\partial_\eta^\ell$ multiplies the integrand by $(-u_*)^kz_*^\ell$. Including an additional factor $x^n$, the absolute value of the resulting integrand is bounded by
\begin{equation}
 C_{n k\ell}(1+x)^{n+3k+2\ell+1}
 \exp[-b_0ax^3/8],
 \qquad n,k,\ell\ge0.
\end{equation}
This bound is integrable and uniform over the chosen source neighborhood.

At the other endpoint, $d(x_e)>0$, $u_e=u_*(x_e)>0$, and
\begin{equation}
 u_*'(x_e)=0,\qquad
 u_*''(x_e)=\frac{18x_e^5\tau_*'(x_e)}{d(x_e)^2}>0,\qquad
 \mu(x)=\frac23u_e^{-1/3}u_*''(x_e)(x-x_e)+O((x-x_e)^2).
\end{equation}
The other factors and all their source derivatives are bounded on a compact interval containing $x_e$. The resulting integrands are therefore bounded by $C(x-x_e)$. On the compact interval between the two endpoint regions, the integrands are continuous and uniformly bounded. For the alternative density $\mu/\tau_*$, the simple zeros of $\mu$ and $\tau_*$ at $x_e$ cancel, leaving a finite positive endpoint limit; its large-$x$ limit is constant. The unit density is also bounded at both ends. Replacing $\mu$ by either choice therefore preserves the integrable bounds, with the endpoint bound replaced by a constant. These bounds justify differentiation under the integral to every order. The integrand is jointly holomorphic in the complex sources, and its integral is holomorphic on $\operatorname{Re}b>0$, $\eta\in\mathbb C$ by the same locally uniform bounds. Restricting to real sources gives real analyticity. Since $Z_c>0$ there, $\log Z_c$ and all normalized polynomial moments are also real analytic.

\section{Rank of the reservoir Fisher matrix}\label{app:fisher}
For a constant vector $(a_1,a_2)$, the quadratic form $a^aG_{ab}a^b$ equals the variance of $a_1u+a_2u^{2/3}$. The density is positive on an open interval of $u$. Zero variance therefore requires this function to be constant throughout the interval. Its derivative $a_1+(2/3)a_2u^{-1/3}$ vanishes identically only if $a_1=a_2=0$. Together with the finite moments established above, this proves that the Fisher matrix is strictly positive definite.

The linear approximation $\delta E_a=E_a'\delta x$ about a localized state gives a covariance matrix of rank one. For observables that are exactly quadratic functions of a centered Gaussian variable with variance $\sigma^2$, the covariance is
\begin{equation}
 \operatorname{Cov}(E_a,E_b)=\sigma^2E_a'E_b'
 +\frac{\sigma^4}{2}E_a''E_b'',\qquad
 \det\operatorname{Cov}=\frac{\sigma^6}{2}(E_1'E_2''-E_2'E_1'')^2.
\end{equation}
Here
\begin{equation}
 u_*'z_*''-z_*'u_*''=-\frac29u_*^{-4/3}(u_*')^3\ne0
\end{equation}
at every interior state. This Gaussian model with quadratic observables shows how the curvature of the mass--charge curve generates a second independent contribution to the covariance.

\section{Energy conditions and electromagnetic propagation}\label{app:empropagation}
We apply the energy conditions to the nonlinear electromagnetic stress tensor, with $\Lambda$ retained on the geometric side of the Einstein equation. Let $s=(\alpha\mathcal F)^{3/4}=q^3/r^3$ measure the local magnetic field strength, and write $\mathcal L_{\mathcal F}=\dd\mathcal L/\dd\mathcal F$. The energy density $\epsilon$, radial pressure $p_r$ and tangential pressure $p_\perp$ are
\begin{equation}
 \epsilon=\frac{\mathcal L}{16\pi}
 =\frac{3q^6}{4\pi\alpha(r^3+q^3)^2},\qquad
 p_r=-\epsilon,\qquad
 p_\perp=\frac{2\mathcal F\mathcal L_{\mathcal F}-\mathcal L}{16\pi}
 =\epsilon\frac{2-s}{1+s}.
\end{equation}
Thus $\epsilon\ge0$, $\epsilon+p_r=0$, and $\epsilon+p_\perp=3\epsilon/(1+s)>0$ for $r>0$. The weak and null energy conditions hold. The remaining strong-energy inequality is
\begin{equation}
 \epsilon+p_r+2p_\perp=2\epsilon\frac{2-s}{1+s}\ge0.
\end{equation}
In the region $r^3<q^3/2$, the negative pressure violates this strong-energy inequality. Near the center, the pressure becomes isotropic and supports the de Sitter-like core. At fixed $q,\alpha$, the stress tensor for $r>0$ is independent of the additional Schwarzschild mass.

The propagation of small electromagnetic perturbations depends on derivatives of $\mathcal L$ with respect to the field invariant. Characteristic analysis gives an ordinary polarization that follows the background light cone and an extraordinary polarization governed by an effective inverse metric \cite{Bronnikov:2022ofk}. For the present $\mathcal L(\mathcal F)$ theory, the effective inverse metric can be written, up to a nonzero conformal factor, as follows:
\begin{equation}
 g_{\rm em}^{\mu\nu}
 =g^{\mu\nu}-4\frac{\mathcal L_{\mathcal F\mathcal F}}
 {\mathcal L_{\mathcal F}}F^\mu{}_\lambda F^{\lambda\nu},
 \qquad
 \chi=1+\frac{2\mathcal F\mathcal L_{\mathcal F\mathcal F}}
 {\mathcal L_{\mathcal F}}=\frac{4-5s}{2(1+s)}.
 \label{eq:emcone}
\end{equation}
The same equation defines the transverse propagation coefficient $\chi$. Here $\mathcal L_{\mathcal F\mathcal F}$ is the second derivative with respect to the field invariant. The coefficient $\chi$ is the squared transverse characteristic speed measured by a local static observer, with the background light speed set to one. In this frame, the extraordinary mode obeys
\begin{equation}
 \Omega^2=k_\parallel^2+\chi k_\perp^2 .
\end{equation}
The local frequency is $\Omega$, and $k_\parallel$ and $k_\perp$ are the wave-vector components parallel and perpendicular to the radial magnetic field. Radial propagation has unit speed. The ordinary electromagnetic polarization and the principal gravitational characteristics follow the background light cone. For finite $r>0$, the field derivative $\mathcal L_{\mathcal F}=18(\alpha\mathcal F)^{1/2}/(1+s)^3$ is positive. Real extraordinary frequencies in all spatial directions require $\chi>0$, or $s<4/5$. Propagation within the background light cone additionally requires $\chi\le1$, or $s\ge2/7$.

In the weak-field exterior, $s\to0$ and $\chi\to2$, so the extraordinary transverse mode propagates outside the background light cone. This behavior accompanies the asymptotic law $\mathcal L\sim12\sqrt\alpha\,\mathcal F^{3/2}$.

The value at the horizon can be written in terms of the dimensionless variables $x=r_+/\sqrt\alpha$ and $p=8\pi P\alpha$, defined in Section~3:
\begin{equation}
 \chi_h=2-\frac{3p}{4}-\frac{9}{4x^2}.
 \label{eq:conehorizon}
\end{equation}
Since $\chi$ increases with $r$ outside the horizon, the conditions $p<8/3$ and $x^2>9/(8-3p)$ ensure a positive horizon value and hyperbolic propagation throughout the exterior with respect to static time. The entire positive-temperature regular branch at $p=1/100$ satisfies these conditions. Characteristic analysis also provides a starting point for studying coupled gravitational and electromagnetic perturbations \cite{Moreno:2002gg}.

\begingroup
\raggedright
\input{references.tex}

\endgroup
\end{document}

%% file: sections/boundary-construction.tex
\subsection{Cavity action and magnetic reservoir}
\label{sec:boundary-construction}
We derive the bath potential from the action in a finite spherical cavity with fixed magnetic flux. We then sum over magnetic flux sectors with weights determined by the bath magnetic potential. Keeping the parent variables $S,Q$ independent displays the thermal and magnetic work in the boundary variation \cite{Simovic:2023yuv}.

Place the cavity wall at a fixed areal radius $R>r_+$ in the static exterior, and define
\begin{equation}
 f_0(R)=1+\frac{8\pi P R^2}{3},\qquad N_0=\sqrt{f_0(R)},\qquad
 N_R=\sqrt{f(R)}>0.
\end{equation}
The prescribed Euclidean geometry of the wall is $S^1_{\beta_R}\times S^2_R$. We fix the proper thermal period $\beta_R$, wall area $4\pi R^2$, pressure $P$, and coupling $\alpha$. The coordinate period is $\beta_t=\beta_R/N_R$, so it varies among configurations with the same wall data. Smoothness at the nonextremal Euclidean horizon, or bolt, requires $\beta_t=1/T_H$. This gives the local temperature $T_R=T_H/N_R$. At fixed $\beta_R$, the reduced family includes configurations with a conical defect; its smooth classical saddles satisfy the bolt condition.

In a fixed magnetic sector, the gauge potential is regular in two angular patches:
\begin{equation}
 A_N=Q(1-\cos\theta)\dd\phi,\qquad
 A_S=-Q(1+\cos\theta)\dd\phi,\qquad
 \frac{1}{4\pi}\int_{S^2}F=Q.
\end{equation}
The transition function between the patches determines the magnetic flux and labels the sectors in the bath sum.

We use the Euclidean action
\begin{equation}
 I_{E,Q}=-\frac{1}{16\pi}\int_{\mathcal M}\sqrt g\,
 (\mathcal R-2\Lambda-\mathcal L)
 -\frac{1}{8\pi}\int_{\partial\mathcal M}\sqrt h\,\mathcal K-I_0.
 \label{eq:cavity-action}
\end{equation}
We use the outward wall normal. The reference term $I_0$ is the complete empty-AdS action with the same proper wall period $\beta_R$. We initially fix the magnetic flux and wall metric. For the purely magnetic ansatz, $n_\mu F^{\mu\nu}=0$, so the radial matter boundary variation vanishes. Fixed flux also removes variations of the transition function between the angular patches.
On the parent solution, the radial Einstein equation gives
\begin{equation}
 \mathcal L=\frac{2(1-f-rf')}{r^2}-2\Lambda,
 \qquad r^2(\mathcal R-2\Lambda-\mathcal L)=-(r^2f')'.
\end{equation}
The radial bulk integral and outer Gibbons--Hawking--York term thus give
$-\beta_t Rf(R)-\beta_t r_+^2f'(r_+)/4$ before reference subtraction. The reference action is $I_0=-\beta_t RN_RN_0$. For a smooth bolt, the horizon term equals $-S$. For a configuration with a conical defect, the curvature contribution $-S(1-\beta_t T_H)$ combines with $-\beta_t T_HS$ to give the same result. The reduced action at fixed flux is therefore
\begin{equation}
 I^{\rm red}_{R,Q}=\beta_RE_R-S,\qquad
 E_R=R(N_0-N_R).
 \label{eq:cavity-energy}
\end{equation}
The quasilocal energy $E_R$ is measured relative to empty AdS.

We can check the magnetic work term independently. Define
\begin{equation}
 H_R(Q)=\frac{q^6}{\alpha(R^3+q^3)},\qquad
 \varphi(r)=\frac{3q^4(2r^3+q^3)}{\sqrt{2\alpha}(r^3+q^3)^2}.
\end{equation}
At fixed $\alpha$, $\partial_QH_R=\varphi(R)$ and
$-\varphi'(r)=Q\mathcal L_{\mathcal F}/r^2$. Thus $\varphi(r_+)-\varphi(R)$ is the magnetic potential difference between the horizon and the wall, obtained by integrating the dual electromagnetic field. Its orientation is chosen to agree with the first law. Differentiating Eq.~\eqref{eq:cavity-energy} and using $f(R)=f_0(R)-2[M-H_R]/R$ gives
\begin{equation}
 \dd E_R=\frac{T_H}{N_R}\dd S+
 \frac{\varphi(r_+)-\varphi(R)}{N_R}\dd Q,
 \qquad (R,P,\alpha\ \hbox{fixed}).
 \label{eq:cavity-firstlaw}
\end{equation}
The magnetic potential at the wall, $\Phi_R=[\varphi(r_+)-\varphi(R)]/N_R$, is the potential difference between the horizon and the wall, redshifted to the wall observer.

Let a large external bath have energy $E_{\rm res}$ and magnetic charge $Q_{\rm res}$. Conservation of total energy and charge, together with the bath first law, gives
\begin{equation}
 \Delta S_{\rm res}=-\beta_R\Delta E_R+
 \beta_R\Phi_{R,B}\Delta Q+O(\Delta^2S_{\rm res}).
\end{equation}
Neglecting second-order terms in the bath entropy gives fixed wall parameters $\beta_R,\Phi_{R,B}$. Equivalently, a Laplace transform of the partition functions at fixed magnetic flux gives
\begin{equation}
 Z_R(\beta_R,\Phi_{R,B})=\int\dd Q\,\nu_R(Q)
 e^{\beta_R\Phi_{R,B}Q}Z_{R,Q}(\beta_R),\qquad
 I^{\rm red}_{R,\Phi}=\beta_R(E_R-\Phi_{R,B}Q)-S.
 \label{eq:cavity-legendre}
\end{equation}
The factor $\nu_R(Q)$ specifies the relative weight of the magnetic sectors. The integral describes a continuous charge variable; for quantized flux, it is replaced by a sum. In the boundary variation, the reduced Legendre term changes $+\beta_R\Phi_R\delta Q$ into $-\beta_R Q\delta\Phi_R$. Thus the magnetic potential is held fixed while the flux varies. At fixed bath parameters,
\begin{equation}
 \delta I^{\rm red}_{R,\Phi}=
 (\beta_RT_H/N_R-1)\delta S+
 \beta_R(\Phi_R-\Phi_{R,B})\delta Q.
\end{equation}
Both coefficients vanish when the wall temperature and magnetic potential equal the corresponding black-hole values. The transform over magnetic sectors therefore gives the grand canonical ensemble at the level of the reduced action.

To take the AdS boundary limit with the time normalization used here, set $\beta_R=N_0\beta_B$ and $\Phi_{R,B}=\Phi_B/N_0$. At fixed state, pressure $P$ and coupling $\alpha$,
\begin{equation}
 N_0E_R\longrightarrow M,\quad
 \frac{N_0}{N_R}\longrightarrow1,\quad \varphi(R)\longrightarrow0,
 \qquad
 I^{\rm red}_{R,\Phi}\longrightarrow\beta_B(M-\Phi_BQ)-S.
 \label{eq:cavity-limit}
\end{equation}
The bath temperature $T_B$ is defined using the normalized asymptotic Killing time. The action and its state derivatives converge on compact neighborhoods of the state space. At finite $R$, the allowed states satisfy $r_+<R$, and the restoring coefficients are obtained from the quasilocal action.

The Euclidean black-hole region extends from the bolt at $r_+$ to the wall. Smoothness at the bolt fixes the thermal period; regularity of the Lorentzian center is an additional condition on the parent parameters. The cavity construction supplies the weight for independent mass and charge variations. In the following subsection, we specify a selection of black-hole configurations with $c=(M-q^3/\alpha)/\sqrt\alpha$ close to zero, together with a reference measure. Its zero-width limit restricts the cavity action to $\beta_R(E_{R,*}-\Phi_{R,B}Q_*)-S_*$ and gives the conditional distribution used below. Matching the wall temperature and magnetic potential selects the common parent equilibria at which we evaluate $K$.